\documentclass[smallextended]{svjour3}       
\smartqed
\usepackage{graphicx}
\usepackage{amsmath}
\usepackage{amssymb}
\usepackage{booktabs}
\usepackage{array}

\numberwithin{equation}{section}
\renewcommand{\theequation}{\thesection.\arabic{equation}}

\newcommand{\GeV}{\,\mathrm{GeV}}

\journalname{Eur. Phys. J. C}
\titlerunning{Two-scale nonlocal structure and CNI sensitivity of $\rho$}
\authorrunning{S. Abdulvahabova et al.}

\begin{document}

\title{Two-Scale Nonlocal Hadronic Structure and CNI Sensitivity of the Forward $\rho$ Parameter in Elastic $pp$ Scattering}

\author{Sajida Abdulvahabova$^{1,a}$ \and
        Irada Afandiyeva$^{2,b}$ \and
        Ebru Copuroglu$^{3,c}$\\[5pt]
        {\normalfont\small\itshape
        $^{1}$Baku State University, Baku, Azerbaijan\\
        $^{2}$Azerbaijan State Oil and Industry University, Baku, Azerbaijan\\
        $^{3}$Tokat Gaziosmanpasha University, Tokat, Turkey}}

\institute{$^{a}$\email{sacidaabdulvahabova@bsu.edu.az} (corresponding author)\\
           $^{b}$\email{afandiyeva.irada@asoiu.edu.az}\\
           $^{c}$\email{ebrucopuroglu@gmail.com}}

\date{Received: date / Accepted: date}

\maketitle

\begin{abstract}
Two-scale hadronic structure and the Kundr\'at--Loka\-j\'i\v{c}ek (KL) and West--Yennie (WY) descriptions of Coulomb--nuclear interference (CNI) are well established, but, to our knowledge, their combined effect on the fitted forward ratio $\rho$ has not been quantified at fixed forward observables. We present such a controlled study for elastic $pp$ scattering at $\sqrt{s}=13$~TeV. A minimal two-scale nonlocal extension of a Gaussian eikonal, with analytic expressions for the transverse scales and the Born-level slope and curvature, is compared with a local single-scale reference at identical $\sigma_{\rm tot}=110$~mb and $\rho_{\rm true}=0.10$. Full eikonalized amplitudes enter the KL treatment of CNI and are fitted with the conventional single-exponential WY form, which separates the overall extraction bias from the additional shift $\Delta\rho_{\rm NL}$ caused by the transverse structure alone. A closure test with an exactly exponential amplitude gives a residual of about $-3\cdot10^{-4}$ for the full WY phase, whereas omitting its form-factor terms produces an artificial shift of about $3\cdot10^{-3}$. For representative two-scale configurations, $\Delta\rho_{\rm NL}$ is of order $10^{-5}$ in $10^{-3}\le|t|\le10^{-2}\GeV^2$, comparable to the closure-test variation. For a configuration partly constrained by the TOTEM forward-cone curvature, $\Delta\rho_{\rm NL}\approx-3.2\cdot10^{-4}$, growing to $-1.6\cdot10^{-3}$ and $-8.4\cdot10^{-3}$ at $|t|_{\max}=0.02$ and $0.05\GeV^2$, where the single-exponential WY form is of limited validity. $\Delta\rho_{\rm NL}$ is configuration- and interval-dependent and not a universal correction to the measured $\rho$; the results are conditional on the adopted KL-to-WY framework.
\end{abstract}

\section{Introduction}
\label{sec:intro}

Coulomb--nuclear interference (CNI) in forward elastic proton--proton scattering provides an important method for determining the ratio of the real to imaginary parts of the hadronic amplitude at zero momentum transfer,
\begin{equation}
\rho=\frac{\mathrm{Re}\,f_H(s,t=0)}{\mathrm{Im}\,f_H(s,t=0)}.
\end{equation}
The traditional description of the interference region is based on the West--Yennie (WY) approach, in which the hadronic amplitude is commonly represented by an exponential dependence on the momentum transfer $t=-q^2$, and the Coulomb contribution is incorporated through an interference phase~\cite{WY}. More general treatments of CNI have subsequently been developed within the eikonal framework. In particular, the formulation of Kundr\'at and Loka\-j\'i\v{c}ek (KL) retains the full momentum-transfer dependence of the hadronic amplitude~\cite{KL1,KL2}. The CNI problem has also been studied extensively in connection with Coulomb-distorted hadronic amplitudes and the limitations of simplified exponential descriptions~\cite{Cahn}.

The importance of the hadronic $t$-dependence is particularly evident at LHC energies. The TOTEM measurement at $\sqrt{s}=13$~TeV reached the CNI region down to $|t|=8\cdot10^{-4}\GeV^2$ and demonstrated the sensitivity of the determination of $\rho$ to the adopted description of the hadronic amplitude~\cite{TOTEM}. Using a flexible non-exponential parametrization, TOTEM found statistically significant curvature of the hadronic amplitude in the forward cone, whereas a single-exponential description was disfavoured over the wider fitting interval~\cite{TOTEM}. Independent ATLAS measurements at the same energy also employed a more flexible $t$-dependence of the hadronic amplitude and reported values of $\rho$ close to those obtained by TOTEM, although with different total-cross-section normalizations~\cite{ATLAS}. A subsequent comparison of the ATLAS and TOTEM measurements further emphasized the role of normalization and amplitude modelling in comparisons of the two data sets~\cite{FKK}.

The transverse structure of hadrons and its implications for elastic scattering have been investigated in various phenomenological models~\cite{Afan}. In particular, two-scale descriptions of hadronic structure have been shown to affect the elastic scattering amplitude and its momentum-transfer dependence~\cite{KPP}. The sensitivity of the extracted parameter $\rho$ to the description of the hadronic amplitude in the CNI region has also been studied extensively. However, the specific effect of a controlled modification of the transverse eikonal structure on the value of $\rho$ obtained through a conventional CNI extraction procedure, with the underlying forward quantities kept fixed, deserves further quantitative investigation. This motivates the present study.

We investigate this question using a minimal two-scale nonlocal extension of a Gaussian hadronic eikonal, in which the second transverse scale is the only additional ingredient; a local single-scale configuration is used as the reference. The local and nonlocal configurations are compared at identical $\sigma_{\rm tot}$ and $\rho_{\rm true}$. The complete eikonalized amplitudes are inserted into the KL representation of CNI~\cite{KL1,KL2}, which retains their full momentum-transfer dependence, and the resulting cross sections are fitted with the conventional WY parametrization~\cite{WY}. This separates the overall extraction bias, $\Delta\rho_{\rm CNI}=\rho_{\rm fit}-\rho_{\rm true}$, from the additional contribution $\Delta\rho_{\rm NL}$, defined as the difference between the values of $\rho$ returned by the same fit for the nonlocal and local configurations. $\Delta\rho_{\rm NL}$ is not a modification of the Coulomb phase or of $\rho_{\rm true}$.

The novelty of this work does not lie in the two-scale hadronic structure itself~\cite{KPP} or in a new CNI formalism. Our contribution is a controlled quantitative study with four elements: (i)~analytic expressions for the transverse scales and for the Born-level slope and curvature of the two-scale eikonal; (ii)~a procedure that separates $\Delta\rho_{\rm NL}$ from $\Delta\rho_{\rm CNI}$; (iii)~the dependence of the extracted $\rho$ on the curvature of the hadronic amplitude and on the fitting interval, including a configuration constrained by the low-$|t|$ curvature coefficients reported by TOTEM; and (iv)~a quantification of the spurious shift of about $3\cdot10^{-3}$ and the spurious model dependence of order $10^{-4}$ that a truncated WY phase, without the proton form-factor terms, introduces. The results are conditional on the KL-to-WY framework and do not define a universal correction to the experimentally extracted $\rho$.

Section~\ref{sec:eikonal} introduces the two-scale eikonal, Sect.~\ref{sec:amp} the hadronic amplitude and forward observables, and Sect.~\ref{sec:cni} the CNI formalism and the shifts in $\rho$. Section~\ref{sec:num} presents the numerical results, and Sects.~\ref{sec:disc} and~\ref{sec:concl} contain the discussion and conclusions. Appendix~\ref{app:closure} gives a closure test of the KL-to-WY procedure.

\section{Two-scale nonlocal hadronic eikonal}
\label{sec:eikonal}

\subsection{Nonlocal transformation of the hadronic profile}

Two-scale descriptions of hadronic transverse structure have been considered previously~\cite{KPP}. We begin with a local Gaussian hadronic opacity,
\begin{equation}
\Omega(b)=\Omega_0\,e^{-b^2/(2B)}.
\label{eq:loc}
\end{equation}
Here $b$ is the transverse impact parameter, $B$ is the basic transverse scale, and $\Omega_0$ determines the overall interaction strength.

The transverse nonlocality is introduced through two Gaussian smearing kernels,
\begin{equation}
K_a(\mathbf b-\mathbf b')=\left[1/(\pi a^2)\right]\exp\!\left[-(\mathbf b-\mathbf b')^2/a^2\right].
\label{eq:kernel}
\end{equation}
For $a=0$, the Gaussian kernel is understood in the distributional limit $K_a(\mathbf b-\mathbf b')\to\delta^2(\mathbf b-\mathbf b')$. Thus, $a_{1,2}^2$ characterize the transverse range of the nonlocal smearing, while $\eta$ specifies the weight of the second transverse component. Each kernel is normalized as
\begin{equation}
\int d^2b'\,K_a(\mathbf b-\mathbf b')=1.
\label{eq:knorm}
\end{equation}
The two-scale nonlocal profile is then defined by
\begin{equation}
\Omega_{\rm NL}(b)=(1-\eta)\int d^2b'\,K_{a_1}(\mathbf b-\mathbf b')\,\Omega_{\rm local}(b')+\eta\int d^2b'\,K_{a_2}(\mathbf b-\mathbf b')\,\Omega_{\rm local}(b').
\label{eq:NLdef}
\end{equation}
The Gaussian convolutions can be evaluated analytically. The resulting profile is
\begin{equation}
\Omega_{\rm NL}(b)=\Omega_0\Big[(1-\eta)(B/B_1)\exp\!\big(-b^2/(2B_1)\big)+\eta\,(B/B_2)\exp\!\big(-b^2/(2B_2)\big)\Big].
\label{eq:NL}
\end{equation}
Because the convolution of two normalized Gaussian profiles increases the width from $B$ to $B_i$ while preserving the total transverse integral, each component acquires the Jacobian factor $B/B_i$. The two effective transverse scales are
\begin{equation}
B_1=B+\frac{a_1^2}{2};\qquad B_2=B+\frac{a_2^2}{2}.
\label{eq:B12}
\end{equation}
Thus, $B_1$ is the broadened transverse scale associated with the first nonlocal kernel, while $B_2$ is the corresponding scale for the second kernel. The factors $(B/B_1)$ and $(B/B_2)$ follow directly from the Gaussian convolution and preserve the integrated normalization,
\begin{equation}
\int d^2b\,\Omega_{\rm NL}(b)=2\pi\Omega_0 B.
\label{eq:intnorm}
\end{equation}
The exact local limit is recovered when both nonlocal ranges vanish, $a_1^2=a_2^2=0$. In this case $B_1=B_2=B$, Eq.~\eqref{eq:NL} reduces identically to Eq.~\eqref{eq:loc}, and the result becomes independent of $\eta$. The mixing parameter satisfies $0\le\eta\le1$. The construction is deliberately minimal: the nonlocality is represented only by two transverse Gaussian scales and their relative weight.

\subsection{Hadronic eikonal}

The hadronic eikonal is written in terms of the opacity as
\begin{equation}
\chi_H(s,b)=\left[(\lambda+i)/2\right]\Omega(b).
\label{eq:chi}
\end{equation}
Here $\Omega(b)$ denotes either the local profile in Eq.~\eqref{eq:loc} or the two-scale profile in Eq.~\eqref{eq:NL}, while $\lambda$ controls the real part of the hadronic eikonal. The corresponding elastic $S$-matrix is related to the eikonal as follows:
\begin{equation}
S_H(s,b)=\exp\!\left[i\chi_H(s,b)\right].
\label{eq:S}
\end{equation}
Since the imaginary part of $\chi_H$ is positive, the modulus of $S_H$ is automatically bounded by unity. Using Eq.~\eqref{eq:chi}, this becomes
\begin{equation}
S_H(s,b)=\exp\!\left[-\left((1-i\lambda)/2\right)\Omega(b)\right].
\label{eq:S2}
\end{equation}
The hadronic profile function is therefore
\begin{equation}
\Gamma_H(s,b)=1-S_H(s,b).
\label{eq:Gamma}
\end{equation}
The local and nonlocal configurations are compared at fixed forward observables. For each transverse configuration, $\Omega_0$ and $\lambda$ are adjusted so that the same reference values of $\sigma_{\rm tot}$ and $\rho_{\rm true}$ are obtained.

\subsection{Born-level origin of the non-exponential behavior}

The origin of the additional momentum-transfer structure can be seen in the Born approximation,
\begin{equation}
1-\exp(i\chi_H)\approx-i\chi_H.
\label{eq:born}
\end{equation}
Using Eqs.~\eqref{eq:NL} and~\eqref{eq:chi}, the corresponding Born amplitude is
\begin{equation}
f_H^{1}(s,t)=\Big[s(\lambda+i)\Omega_0 B/2\Big]\Big[(1-\eta)\exp(B_1 t/2)+\eta\exp(B_2 t/2)\Big].
\label{eq:f1}
\end{equation}
Thus, the two-scale transverse structure generates a superposition of two transverse momentum scales already before eikonalization, while the full eikonal calculation subsequently transforms this Born-level structure into a non-trivial momentum-transfer dependence of the complete hadronic amplitude. The Born effective slope is defined by~\cite{AA}
\begin{equation}
B^{1}_{\rm eff}(t)=2\,\frac{d}{dt}\ln\left|f_H^{1}(s,t)\right|.
\label{eq:Beff1}
\end{equation}
At the forward point,
\begin{equation}
B^{1}_{\rm eff}(0)=(1-\eta)B_1+\eta B_2.
\label{eq:Beff10}
\end{equation}
The corresponding forward curvature is
\begin{equation}
\left[\frac{d^2}{dt^2}\ln\left|f_H^{1}(s,t)\right|\right]_{t=0}=\eta(1-\eta)(B_1-B_2)^2/4.
\label{eq:curv}
\end{equation}
The curvature is non-negative and vanishes when the two transverse scales coincide or when one component is absent.

After full eikonalization, the amplitude is no longer given by the simple two-exponential form in Eq.~\eqref{eq:f1}. In particular, even the local single-scale configuration generally develops a non-trivial momentum-transfer dependence. The role of the nonlocal extension is therefore to modify this existing non-exponential structure by introducing an additional transverse scale.

\section{Hadronic amplitude and forward observables}
\label{sec:amp}

\subsection{Hadronic elastic amplitude}

The hadronic amplitude is written in the high-energy eikonal normalization commonly used in elastic scattering~\cite{Cahn}. The complete eikonalized hadronic amplitude is obtained from the profile function defined in Sect.~\ref{sec:eikonal}:
\begin{equation}
f_H(s,t)=is\int_0^\infty b\,db\,J_0(qb)\left[1-S_H(s,b)\right].
\label{eq:fH}
\end{equation}
Equation~\eqref{eq:fH} is used without imposing an exponential approximation on the momentum-transfer dependence of the amplitude.

\subsection{Differential and total cross sections}

With the normalization adopted in the present work, the hadronic differential cross section is
\begin{equation}
\frac{d\sigma_H}{dt}=\frac{\pi}{s^2}\left|f_H(s,t)\right|^2.
\label{eq:dsH}
\end{equation}
The total cross section follows from the optical theorem,
\begin{equation}
\sigma_{\rm tot}=\frac{4\pi}{s}\,\mathrm{Im}\,f_H(s,0).
\label{eq:stot}
\end{equation}
The forward ratio of the real and imaginary parts of the hadronic amplitude is
\begin{equation}
\rho_{\rm true}=\frac{\mathrm{Re}\,f_H(s,0)}{\mathrm{Im}\,f_H(s,0)}.
\label{eq:rho}
\end{equation}
The quantity $\rho_{\rm true}$ characterizes the hadronic amplitude itself and is defined before the electromagnetic contribution is introduced. In the controlled numerical comparison, the local and nonlocal configurations are normalized to the same reference values of $\sigma_{\rm tot}$ and $\rho_{\rm true}$. Consequently, a subsequent difference in the values of $\rho$ obtained from CNI fits is not caused by a difference in the imposed forward normalization.

\subsection{Effective hadronic slope}

The momentum-transfer dependence of the complete hadronic amplitude is characterized by
\begin{equation}
B_{\rm eff}(t)=2\,\frac{d}{dt}\ln\left|f_H(s,t)\right|.
\label{eq:Beff}
\end{equation}
For a strictly exponential amplitude, $B_{\rm eff}(t)$ would be independent of $t$. The eikonalized amplitudes considered here generally do not satisfy this condition, even for the local single-scale model. The local configuration is therefore used as a single-scale reference rather than as an exactly exponential hadronic amplitude. The two-scale configurations modify $B_{\rm eff}(t)$ through the additional transverse scale introduced in Sect.~\ref{sec:eikonal}. The calculated $B_{\rm eff}(t)$ provides a direct characterization of the change in hadronic momentum-transfer dependence before the Coulomb contribution is included.

\section{Coulomb--nuclear interference}
\label{sec:cni}

\subsection{Coulomb contribution}

In the high-energy normalization used here, and to leading order in the fine-structure constant $\alpha$, the proton--proton Coulomb amplitude is written as~\cite{Cahn}
\begin{equation}
f_C(t)=-\frac{2\alpha s}{|t|}\,G^2(t).
\label{eq:fC}
\end{equation}
Here $G(t)$ is the proton electromagnetic form factor. From this point on, all formulas are in natural units. We use the standard dipole form,
\begin{equation}
G(t)=\frac{1}{\left(1+\dfrac{|t|}{\Lambda^2}\right)^{2}},\qquad \Lambda^2=0.71\GeV^2.
\label{eq:G}
\end{equation}
Equation~\eqref{eq:fC} gives the pure Coulomb contribution
\begin{equation}
\frac{d\sigma_C}{dt}=\frac{4\pi\alpha^2G^4(t)}{t^2}.
\label{eq:dsC}
\end{equation}
Thus, in the limit $G(t)\to1$, the standard high-energy Rutherford behavior is recovered.

\subsection{Kundr\'at--Loka\-j\'i\v{c}ek representation}

In the present work, the KL representation~\cite{KL1,KL2} is adopted as a specified framework for comparing the CNI sensitivity of the local and nonlocal hadronic amplitudes. We do not assume that this prescription is unique or theoretically complete; alternative treatments and their implications for the extraction of $\rho$ have been discussed in Ref.~\cite{PT}.

To connect the normalization of Eq.~\eqref{eq:fH} with that commonly used in experimental analyses, we introduce the nuclear amplitude $A_N(s,t)$,
\begin{equation}
A_N(s,t)=\frac{p}{\sqrt s}\,f_H(s,t),
\label{eq:AN}
\end{equation}
where $p$ is the center-of-mass momentum of the incident proton:
\begin{equation}
p=\sqrt{(s/4)-m_p^2}.
\label{eq:p}
\end{equation}
With this definition,
\begin{equation}
\frac{d\sigma}{dt}=\frac{\pi}{sp^2}\left|A_N(s,t)\right|^2.
\label{eq:dsAN}
\end{equation}
The forward ratio is unchanged,
\begin{equation}
\rho_{\rm true}=\frac{\mathrm{Re}\,A_N(s,t=0)}{\mathrm{Im}\,A_N(s,t=0)}.
\label{eq:rhoAN}
\end{equation}
The Coulomb--nuclear interference cross section is calculated in the Kundr\'at--Loka\-j\'i\v{c}ek representation,
\begin{equation}
\frac{d\sigma^{C+N}}{dt}=\frac{\pi}{sp^2}\left|-\frac{\alpha s}{|t|}\,G^2(t)+A_N(s,t)\left[1-i\alpha G_{\rm KL}(s,t)\right]\right|^2,
\label{eq:dsCN}
\end{equation}
where $G_{\rm KL}(s,t)$ denotes the KL interference function. The KL function is
\begin{equation}
G_{\rm KL}(s,t)=\int_{-4p^2}^{0}dt'\ln\!\left(\frac{t'}{t}\right)\frac{dG^2(t')}{dt'}-\int_{-4p^2}^{0}dt'\left[\frac{A_N(s,t')}{A_N(s,t)}-1\right]\frac{I(t,t')}{2\pi}.
\label{eq:GKL}
\end{equation}
The angular integral is
\begin{equation}
I(t,t')=\int_0^{2\pi}d\varphi\;G^2(t'')/t''.
\label{eq:I}
\end{equation}
The variable appearing in the form factor is
\begin{equation}
t''=-\tau-\tau'-2\sqrt{\tau\tau'}\cos\varphi,
\label{eq:tpp}
\end{equation}
accounted for by switching to the variables $\tau=|t|$, $\tau'=|t'|$. The key feature of Eq.~\eqref{eq:GKL} is the ratio $A_N(s,t')/A_N(s,t)$. It retains the complete momentum-transfer dependence of the hadronic amplitude. No single-exponential approximation is imposed at the KL stage.

\subsection{High-energy form in the present normalization}

In the high-energy limit, Eq.~\eqref{eq:dsAN} can be rewritten in the normalization used in the present work. At $\sqrt s=13$~TeV, $p\approx\sqrt s/2$, Eq.~\eqref{eq:dsCN} becomes
\begin{equation}
\frac{d\sigma^{C+N}}{dt}=\pi\left|-\frac{2\alpha}{|t|}\,G^2(t)+\frac{f_H(s,t)}{s}\left[1-i\alpha G_{\rm KL}(s,t)\right]\right|^2,
\label{eq:dsCN2}
\end{equation}
which reduces to the pure Coulomb result when the hadronic amplitude is omitted. This is the expression used for the numerical CNI calculations.

\subsection{Conventional West--Yennie extraction}

The CNI cross section calculated from the complete hadronic amplitude is subsequently analyzed with a conventional West--Yennie parametrization~\cite{WY}. At the fitting stage, the hadronic modulus is approximated by a single exponential, $\left|A_N^{\rm WY}(t)\right|\propto\exp(B_{\rm fit}t/2)$, and the conventional West--Yennie phase including the proton form factor is used,
\begin{multline}
\varphi^{\rm WY}(t)=-\Big[\ln\!\big(B_{\rm fit}|t|/2\big)+\gamma_E+\ln\!\big(1+8/(B_{\rm fit}\Lambda^2)\big)\\
+\big(4|t|/\Lambda^2\big)\ln\!\big(4|t|/\Lambda^2\big)+2|t|/\Lambda^2\Big],
\label{eq:phiWY}
\end{multline}
where $\gamma_E$ is Euler's constant and $\Lambda^2=0.71\GeV^2$. For comparison, the truncated phase $\varphi=-\left[\ln(B_{\rm fit}|t|/2)+\gamma_E\right]$ (``simple phase'') is also considered. The term $\alpha\ln\!\big(1+8/(B_{\rm fit}\Lambda^2)\big)\approx2.8\cdot10^{-3}$ for $B_{\rm fit}\approx24\GeV^{-2}$ is of the same size as the shifts of $\rho$ discussed below, so the two prescriptions must be distinguished. The Coulomb--nuclear differential cross section in the conventional West--Yennie parametrization is written as
\begin{equation}
\frac{d\sigma_{\rm WY}}{dt}=\pi\left|-\frac{2\alpha}{|t|}\,G^2(t)\,e^{i\alpha\varphi_{\rm WY}(t)}+\frac{\sigma^{\rm fit}_{\rm tot}}{4\pi}\left(\rho^{\rm WY}_{\rm fit}+i\right)e^{B_{\rm fit}t/2}\right|^2.
\label{eq:dsWY}
\end{equation}
Here $\sigma^{\rm fit}_{\rm tot}$ must be expressed in natural units, $\GeV^{-2}$, when this formula is used with $t$ in $\GeV^2$. The fitted parameters are $\sigma^{\rm fit}_{\rm tot}$, $\rho^{\rm WY}_{\rm fit}$ and $B_{\rm fit}$. The value $\rho^{\rm WY}_{\rm fit}$ obtained in this way is not assumed to coincide with the intrinsic hadronic quantity $\rho_{\rm true}$. The overall CNI extraction shift is therefore defined as
\begin{equation}
\Delta\rho_{\rm CNI}=\rho^{\rm WY}_{\rm fit}-\rho_{\rm true}.
\label{eq:dCNI}
\end{equation}
To isolate the contribution associated specifically with the change from the local to the two-scale nonlocal transverse structure, we define
\begin{equation}
\Delta\rho_{\rm NL}=\rho^{\rm WY}_{\rm fit,NL}-\rho^{\rm WY}_{\rm fit,Local}.
\label{eq:dNL}
\end{equation}
The same fitting procedure, fitting interval, and parameter freedom are used for all model configurations. The two shifts in Eqs.~\eqref{eq:dCNI} and~\eqref{eq:dNL} have different meanings. $\Delta\rho_{\rm CNI}$ measures the overall difference between the conventional fitted value and the underlying hadronic value, whereas $\Delta\rho_{\rm NL}$ isolates the additional effect produced by the change in transverse hadronic structure. In general,
\begin{equation}
\Delta\rho_{\rm NL}\neq\Delta\varphi.
\label{eq:neq}
\end{equation}
The quantity $\Delta\rho_{\rm NL}$ is determined from the complete CNI interference pattern and the subsequent fitting procedure. It is therefore not interpreted as a modification of the Coulomb phase.

The KL and WY expressions are used at two distinct stages of the analysis. First, the full hadronic amplitude obtained from the eikonal model is used to construct the Coulomb--nuclear differential cross section within the KL formalism. This distribution is then treated as the reference curve for a conventional WY fit. The WY parametrization is not applied as an additional phase correction to the KL amplitude. Instead, it is used independently to determine the fitted parameters $\sigma^{\rm fit}_{\rm tot}$, $\rho^{\rm WY}_{\rm fit}$ and $B_{\rm fit}$.

\section{Numerical results and analysis}
\label{sec:num}

\subsection{Representative model configurations}

The numerical calculations are performed at $\sqrt s=13$~TeV. The representative local and two-scale nonlocal configurations are constructed with the common reference values $\sigma_{\rm tot}=110$~mb and $\rho_{\rm true}=0.10$, $B=20\GeV^{-2}$, fitting interval $10^{-3}\le|t|\le10^{-2}\GeV^2$, and parameters are listed in Table~\ref{tab:params}.

\begin{table}
\caption{Parameters of the local and two-scale nonlocal eikonal models}
\label{tab:params}
\centering
\small
\resizebox{\linewidth}{!}{%
\begin{tabular}{lccccccc}
\hline\noalign{\smallskip}
Model & $a_1^2$ (GeV$^{-2}$) & $a_2^2$ (GeV$^{-2}$) & $\eta$ & $B_1$ (GeV$^{-2}$) & $B_2$ (GeV$^{-2}$) & $\Omega_0$ & $\lambda$ \\
\noalign{\smallskip}\hline\noalign{\smallskip}
Local & 0 & 0  & 0    & 20.00 & 20.00 & 3.14340521 & 0.14212084 \\
NL$_1$ & 2 & 6  & 0.10 & 21.00 & 23.00 & 3.07341440 & 0.13877671 \\
NL$_2$ & 2 & 12 & 0.25 & 21.00 & 26.00 & 3.02382296 & 0.13636870 \\
\noalign{\smallskip}\hline
\end{tabular}}
\end{table}

The comparison is therefore controlled with respect to the forward normalization. The differences between the models arise from their transverse structure and the resulting momentum-transfer dependence of the hadronic amplitude.

\subsection{Effective slope of the hadronic amplitude}

\begin{figure}
\centering
\includegraphics[width=\textwidth]{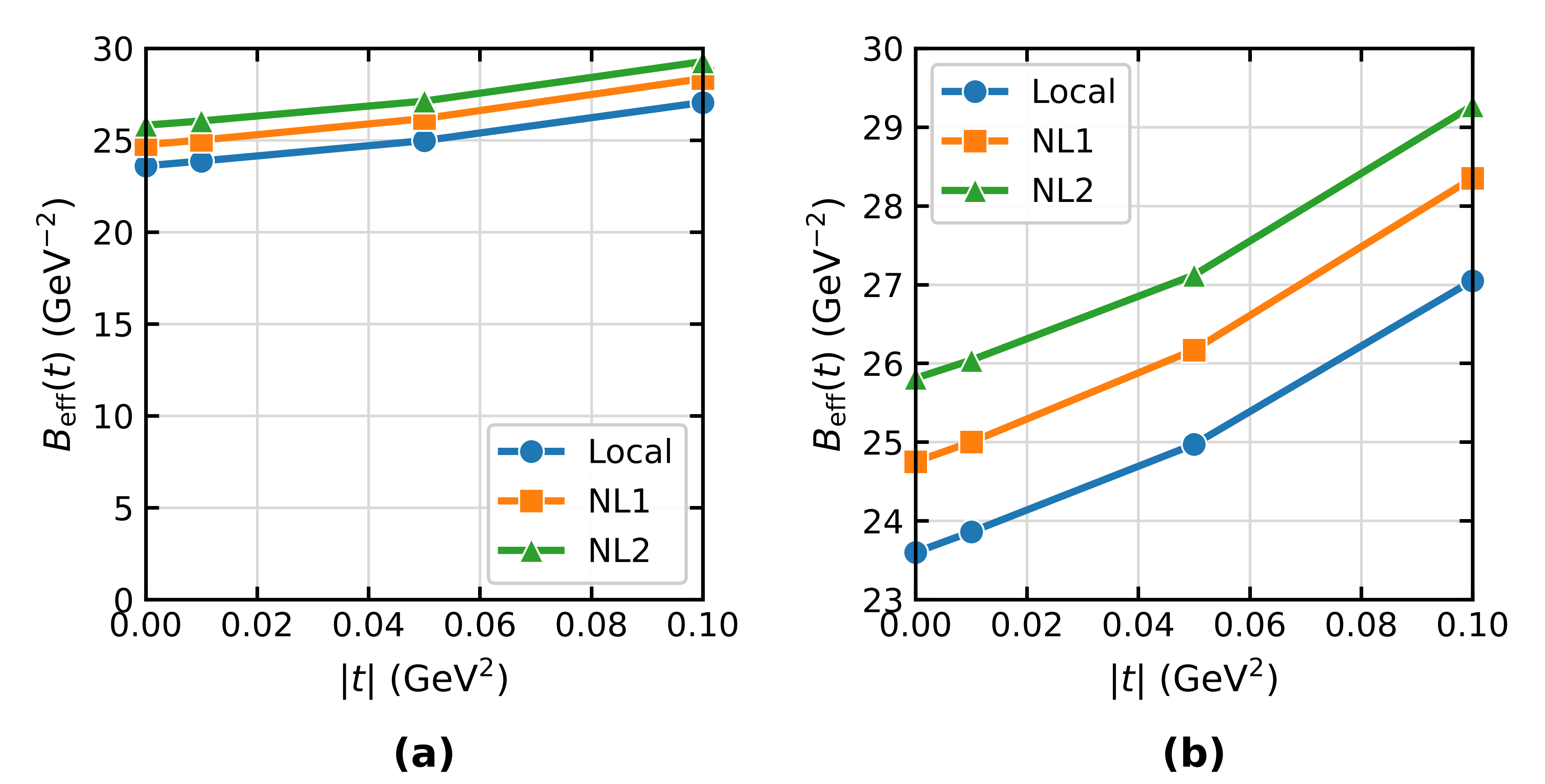}
\caption{Effective slope $B_{\rm eff}(t)$ of the full eikonalized hadronic amplitude for the Local, NL$_1$, and NL$_2$ configurations as a function of the squared four-momentum transfer $|t|$. Panel (a) shows the full vertical range, while panel (b) provides an enlarged view of the slope interval.}
\label{fig:Beff}
\end{figure}

The calculated effective slope is shown in Fig.~\ref{fig:Beff}. For the local configuration, $B_{\rm eff}(0)=23.621\GeV^{-2}$, for the two nonlocal configurations, $B_{\rm eff}(0)=24.769\GeV^{-2}$ (NL$_1$), $B_{\rm eff}(0)=25.821\GeV^{-2}$ (NL$_2$).

At $|t|=0.10\GeV^2$, the corresponding values are $B_{\rm eff}=27.064\GeV^{-2}$ (Local), $B_{\rm eff}=28.357\GeV^{-2}$ (NL$_1$), $B_{\rm eff}=29.291\GeV^{-2}$ (NL$_2$). The effective slope increases with $|t|$ in all three configurations. The local amplitude is therefore not a strict single exponential after eikonalization. The two-scale nonlocal configurations exhibit larger values of $B_{\rm eff}(t)$ throughout the considered interval, showing the influence of the additional transverse scale on the non-exponential structure of the hadronic amplitude. The result is important for the CNI analysis because the KL representation retains the complete momentum-transfer dependence of this amplitude, whereas the subsequent WY extraction replaces it by a single-exponential description.

The momentum-transfer analysis can be complemented by examining the inelastic overlap function in impact-parameter space. Using the eikonal $S$-matrix defined in Eq.~\eqref{eq:S2}, this function is given by
\begin{equation}
G_{\rm inel}(b)=1-\left|S_H(b)\right|^2=1-\exp\!\left[-\Omega(b)\right].
\label{eq:Ginel}
\end{equation}

\begin{figure}
\centering
\includegraphics[width=0.6\textwidth]{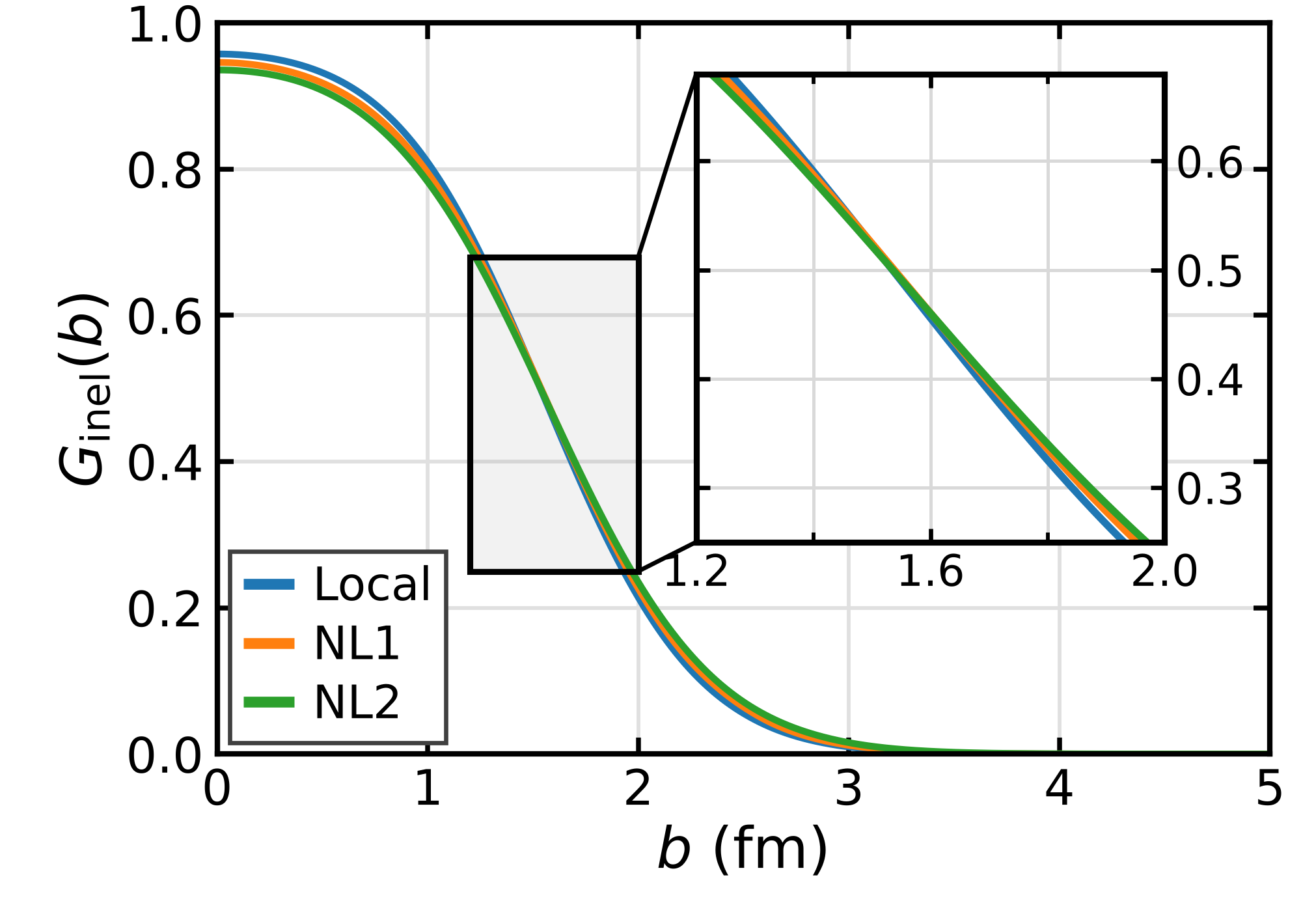}
\caption{Inelastic overlap function $G_{\rm inel}(b)$ in impact-parameter space for the Local, NL$_1$, and NL$_2$ configurations. The inset provides an enlarged view of the region where the profiles cross.}
\label{fig:Ginel}
\end{figure}

Figure~\ref{fig:Ginel} shows the inelastic overlap functions for the Local, NL$_1$, and NL$_2$ configurations. In the central region, the nonlocal configurations exhibit a lower inelastic overlap than the local reference. The profiles approach one another and cross at approximately $b\approx1.5$~fm. At larger impact parameters, the ordering is reversed, with the NL$_2$ profile exhibiting the most extended peripheral tail. This behavior indicates that the two-scale transverse structure does not produce a uniform enhancement or suppression of the inelastic overlap. Instead, it redistributes the interaction in impact-parameter space, reducing the central overlap while enhancing the peripheral contribution. The effect becomes more pronounced as the second transverse scale is increased.

\subsection{CNI calculation and conventional extraction of $\rho$}
\label{sec:fit}

The complete hadronic amplitudes obtained from the local and nonlocal eikonal configurations are used in the KL representation described in Sect.~\ref{sec:cni}. The numerical CNI calculation is performed with the proton dipole electromagnetic form factor and with the full momentum-transfer dependence of the corresponding hadronic amplitude. The main CNI fitting interval is $10^{-3}\GeV^2\le|t|\le10^{-2}\GeV^2$. For each model, the resulting CNI distribution is fitted with the same conventional West--Yennie parametrization. The fitting parameters are $\sigma^{\rm fit}_{\rm tot}$, $\rho^{\rm WY}_{\rm fit}$ and $B_{\rm fit}$. The WY parameters are determined by minimizing the logarithmic residual between the KL differential cross section and the conventional WY parametrization over the selected fitting interval. The normalized logarithmic mean-square residual to be minimized is defined as
\begin{equation}
Q\big(\sigma^{\rm fit}_{\rm tot},\rho^{\rm WY}_{\rm fit},B_{\rm fit}\big)=\frac{1}{\ln(\tau_{\max}/\tau_{\min})}\int_{\tau_{\min}}^{\tau_{\max}}\frac{d\tau}{\tau}\left[\ln\frac{(d\sigma/dt)_{\rm KL}}{(d\sigma/dt)_{\rm WY}}\right]^2.
\label{eq:Q}
\end{equation}
Here, $(d\sigma/dt)_{\rm KL}$ denotes the differential cross section calculated within the KL formalism, whereas $(d\sigma/dt)_{\rm WY}$ denotes the cross section in the West--Yennie parametrization and $\tau_{\min}=0.001\GeV^2$, $\tau_{\max}=0.010\GeV^2$. The logarithmic measure $d\tau/\tau$ assigns equal weight to equal intervals in $\ln\tau$. The minimization is performed with respect to the three WY parameters, while the parameters of the underlying local or nonlocal eikonal are kept fixed. The functional $Q$ measures the difference between two theoretical distributions; it is not a statistical chi-square constructed from experimental data.

The numerical evaluation of the KL integral was performed with an upper cutoff $\tau'_{\max}=16\GeV^2$. The impact-parameter integration used 3200 Gauss--Legendre nodes over $0\le b\le70\GeV^{-1}$. The hadronic amplitude entering the $\tau'$ integration was interpolated using a PCHIP scheme on a combined grid of 1000 logarithmically spaced and 5000 linearly spaced points. The angular integral over $\varphi$ was evaluated analytically, and the diagonal singular contribution was treated separately. The stability with respect to the upper integration cutoff was checked by comparing $\tau'_{\max}=8$ and $16\GeV^2$. These tests showed changes in $\rho^{\rm WY}_{\rm fit}$ and $B_{\rm fit}$ of less than $10^{-6}$.

\subsection{Main numerical results}

The results obtained in the principal fitting interval for $\rho^{\rm WY}_{\rm fit}$ and $B_{\rm fit}$, $0.001\le|t|\le0.01\GeV^2$ are summarized in Table~\ref{tab:main} (simple phase) and Table~\ref{tab:phases}. Table~\ref{tab:phases} gives the fitted values for the same KL curves with the full phase~\eqref{eq:phiWY}.

\begin{table*}
\caption{Fitted values of the total cross section, $\rho$ and the effective slope, together with the overall CNI extraction shift and the additional nonlocal contribution with simple phase.}
\label{tab:main}
\centering
\small
\resizebox{\linewidth}{!}{%
\begin{tabular}{lcccccc}
\hline\noalign{\smallskip}
Model & $\sigma^{\rm fit}_{\rm tot}$ (mb) & $\rho_{\rm true}$ & $\rho^{\rm WY}_{\rm fit}$ & $B_{\rm fit}$ (GeV$^{-2}$) & $\Delta\rho_{\rm CNI}$ & $\Delta\rho_{\rm NL}$ \\
\noalign{\smallskip}\hline\noalign{\smallskip}
Local & 110.09693 & 0.10000 & 0.09700466 & 23.78413 & $-2.99534\cdot10^{-3}$ & --- \\
NL$_1$ & 110.09427 & 0.10000 & 0.09713010 & 24.93460 & $-2.86990\cdot10^{-3}$ & $+1.25442\cdot10^{-4}$ \\
NL$_2$ & 110.09009 & 0.10000 & 0.09721490 & 25.97558 & $-2.78510\cdot10^{-3}$ & $+2.10238\cdot10^{-4}$ \\
\noalign{\smallskip}\hline
\end{tabular}}
\end{table*}

\begin{table}
\caption{Fitted $\rho$ and shifts with the simple and the full WY phase ($\rho_{\rm true}=0.1$; $10^{-3}\le|t|\le10^{-2}\GeV^2$).}
\label{tab:phases}
\centering
\small
\begin{tabular}{lccccc}
\hline\noalign{\smallskip}
Model & $\rho_{\rm fit}$, simple & $\rho_{\rm fit}$, full & $\Delta\rho_{\rm CNI}$, full & $\Delta\rho_{\rm NL}$, simple & $\Delta\rho_{\rm NL}$, full \\
\noalign{\smallskip}\hline\noalign{\smallskip}
Local & 0.09700466 & 0.099804 & $-1.96\cdot10^{-4}$ & --- & --- \\
NL$_1$ & 0.09713010 & 0.099819 & $-1.81\cdot10^{-4}$ & $+1.25\cdot10^{-4}$ & $+1.6\cdot10^{-5}$ \\
NL$_2$ & 0.09721490 & 0.099811 & $-1.89\cdot10^{-4}$ & $+2.10\cdot10^{-4}$ & $+0.8\cdot10^{-5}$ \\
\noalign{\smallskip}\hline
\end{tabular}
\end{table}

For the representative configurations considered here, the overall shift $\Delta\rho_{\rm CNI}$ obtained with the full WY phase is of order $10^{-4}$, whereas the additional nonlocal contribution $\Delta\rho_{\rm NL}$ is of order $10^{-5}$ in the principal near-forward fitting interval. With the simple phase the overall shift is about an order of magnitude larger, which shows a strong dependence on the phase prescription; for the local reference, $\Delta\rho_{\rm CNI}$ decreases from approximately $3\cdot10^{-3}$ to $2\cdot10^{-4}$. Thus, the large shift and the stronger model dependence observed in Table~\ref{tab:main} arise mainly from the omission of the Coulomb-phase term $\alpha\ln\!\big(1+8/(B_{\rm fit}\Lambda^2)\big)$, which depends on $B_{\rm fit}$ and therefore differs between the models. We note that the absolute $\Delta\rho_{\rm CNI}$ obtained with the full phase is of the same order as the residual of the KL-to-WY procedure found in the closure test for an exact exponential amplitude (about $-3\cdot10^{-4}$, Appendix~\ref{app:closure}). It therefore reflects mainly the accuracy of the KL-to-WY comparison itself and should not be read as a physical bias of the WY extraction; only differences between configurations at the same fitting prescription, such as $\Delta\rho_{\rm NL}$, are meaningful in this study. Table~\ref{tab:phases} distinguishes two effects: the overall difference between the WY-extracted and underlying values of $\rho$, and the additional change associated with the two-scale transverse structure. The positive values of $\Delta\rho_{\rm NL}$ for NL$_1$ and NL$_2$ indicate slightly higher fitted values of $\rho$ than for the local reference; the fitted values remain below $\rho_{\rm true}=0.1$, consistent with the closure-test residual. Since these additional shifts are of order $10^{-5}$, comparable to the variation of the closure-test residual with the input slope $B$ (Appendix~\ref{app:closure}), they should be interpreted with caution.

Thus, the two-scale transverse structure produces an additional, configuration-dependent modification of the value of $\rho$ returned by the conventional WY extraction, while leaving the underlying forward ratio unchanged. The numerical values depend on the specified fitting prescription and the selected momentum-transfer interval. They should therefore be interpreted as results of a controlled phenomenological comparison rather than as universal corrections to the experimentally extracted value of $\rho$.

\subsection{Dependence on the fitting interval}

\begin{figure}
\centering
\includegraphics[width=0.75\textwidth]{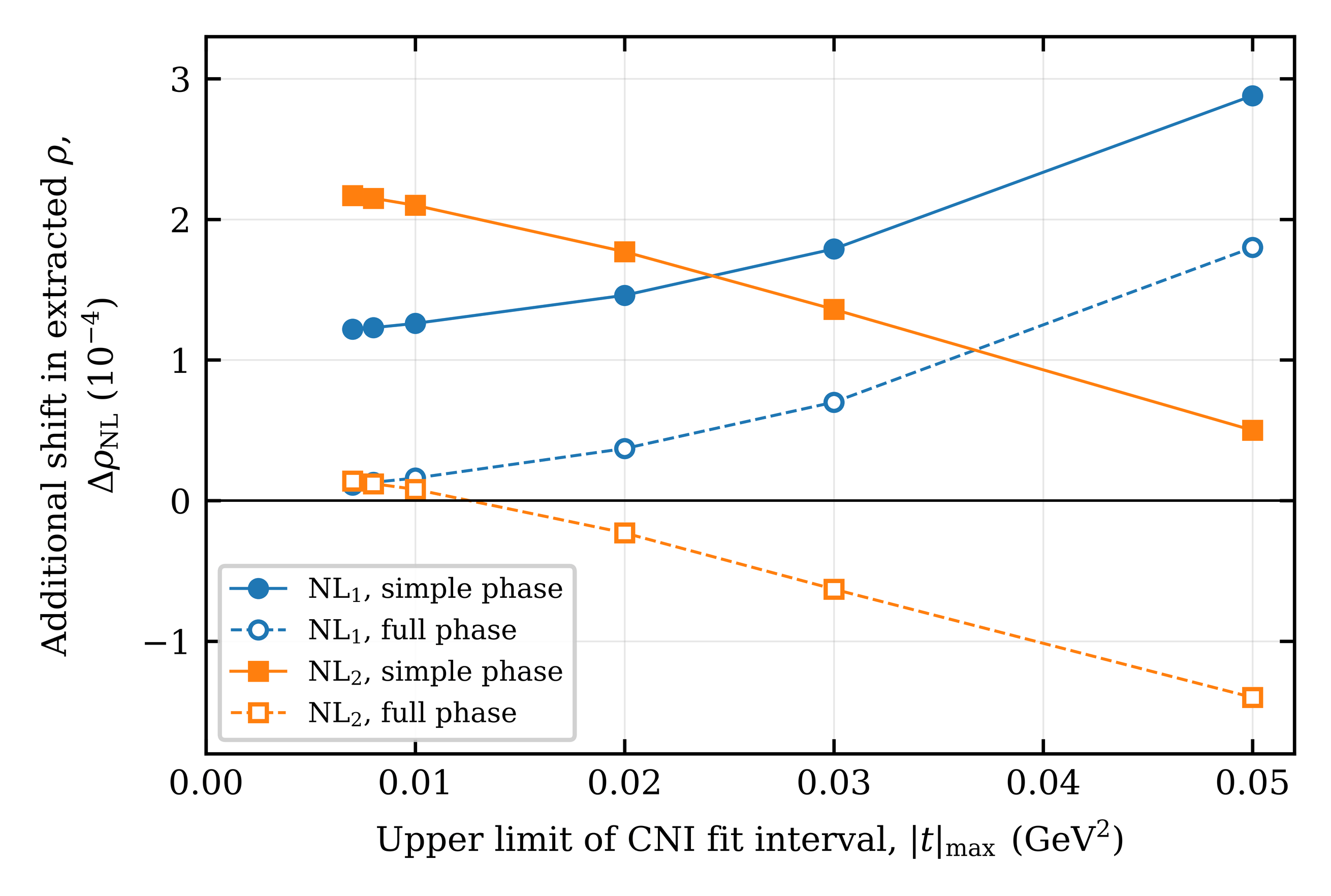}
\caption{Dependence of $\Delta\rho_{\rm NL}$ on the upper bound of the fitting interval, for the simple (filled markers) and full (open markers) West--Yennie phase. Lines are guides to the eye. Crossings of the curves have no independent physical meaning: they show only that the shifts for different configurations coincide at a given fitting interval. The sign change of $\Delta\rho_{\rm NL}$ for NL$_2$ shows that $\Delta\rho_{\rm NL}$ is not a universal constant.}
\label{fig:interval}
\end{figure}

To examine whether the additional nonlocal contribution represents a universal correction, we vary the upper limit of the fitting interval while keeping the lower limit fixed at $|t|_{\min}=10^{-3}\GeV^2$. The resulting values of $\Delta\rho_{\rm NL}$ for the NL$_1$ and NL$_2$ configurations are listed in Table~\ref{tab:interval} and are displayed in Fig.~\ref{fig:interval}.

\begin{table}
\caption{$\Delta\rho_{\rm NL}$ versus the upper limit of the fitting interval, simple and full phase.}
\label{tab:interval}
\centering
\small
\begin{tabular}{lcccc}
\hline\noalign{\smallskip}
$|t|_{\max}$, GeV$^2$ & NL$_1$ simple & NL$_1$ full & NL$_2$ simple & NL$_2$ full \\
\noalign{\smallskip}\hline\noalign{\smallskip}
0.007 & $+1.22\cdot10^{-4}$ & $+1.1\cdot10^{-5}$ & $+2.17\cdot10^{-4}$ & $+1.4\cdot10^{-5}$ \\
0.008 & $+1.23\cdot10^{-4}$ & $+1.3\cdot10^{-5}$ & $+2.15\cdot10^{-4}$ & $+1.2\cdot10^{-5}$ \\
0.010 & $+1.25\cdot10^{-4}$ & $+1.6\cdot10^{-5}$ & $+2.10\cdot10^{-4}$ & $+0.8\cdot10^{-5}$ \\
0.020 & $+1.46\cdot10^{-4}$ & $+3.7\cdot10^{-5}$ & $+1.77\cdot10^{-4}$ & $-2.3\cdot10^{-5}$ \\
0.030 & $+1.79\cdot10^{-4}$ & $+7.0\cdot10^{-5}$ & $+1.36\cdot10^{-4}$ & $-6.3\cdot10^{-5}$ \\
0.050 & $+2.88\cdot10^{-4}$ & $+1.8\cdot10^{-4}$ & $+0.50\cdot10^{-4}$ & $-1.4\cdot10^{-4}$ \\
\noalign{\smallskip}\hline
\end{tabular}
\end{table}

With the full phase, $\Delta\rho_{\rm NL}$ remains at the $10^{-5}$ level for $|t|_{\max}\le0.01\GeV^2$ and grows at wider windows; for NL$_2$ it changes sign. This growth reflects the non-exponential curvature of the amplitude, which a single exponential cannot absorb: for the local model $\Delta\rho_{\rm CNI}$ itself reaches $+5\cdot10^{-3}$ at $|t|_{\max}=0.05\GeV^2$. $\Delta\rho_{\rm NL}$ is therefore not a universal constant of the nonlocal model; it depends on the complete hadronic amplitude, the interval and the fitting prescription. Since the $|t|$-dependent terms of the phase~\eqref{eq:phiWY} were derived for small $|t|$ and an exponential amplitude, results for wide intervals should be interpreted with caution.

\subsection{Experimentally constrained two-scale configuration}

To examine the compatibility of the two-scale nonlocal parametrization with the experimentally observed forward hadronic amplitude, we consider an experimentally constrained configuration, denoted by NL$_{\rm exp}$. At $\sqrt s=13$~TeV, the TOTEM parametrization of the modulus of the nuclear amplitude is taken in the form $|A_N(t)|=|A_N(0)|\exp(b_1t+b_2t^2+b_3t^3)$, with the central values $b_1=10.64\GeV^{-2}$, $b_2=4.1\GeV^{-4}$ and $b_3=10.3\GeV^{-6}$, obtained over the interval $|t|\le0.15\GeV^2$.

The NL$_{\rm exp}$ configuration is specified by $B=10.8050\GeV^{-2}$, $a_1^2=0$, $a_2^2=35.4618\GeV^{-2}$, $\eta=0.28832$, $\Omega_0=6.83169977$ and $\lambda=0.16390830$. The corresponding effective transverse scales are $B_1=10.8050\GeV^{-2}$ and $B_2=28.5359\GeV^{-2}$.

For comparison, we use a local reference configuration, Local$_{\rm ref}$, with $B=17.5095\GeV^{-2}$, $\Omega_0=3.80968163$ and $\lambda=0.15124645$. The parameter $B$ is chosen so that the forward effective slope of the fully eikonalized Local$_{\rm ref}$ amplitude coincides with that of the NL$_{\rm exp}$ configuration. Numerically, we obtain $B_{\rm eff}(0)=21.280002\GeV^{-2}$ for Local$_{\rm ref}$ and $21.279967\GeV^{-2}$ for NL$_{\rm exp}$.

The full eikonalized hadronic amplitudes of both configurations were fitted by the same cubic parametrization over $0\le|t|\le0.15\GeV^2$. The fits were performed using uniform sampling in $|t|$ and unweighted least squares. The resulting coefficients are compared with the central TOTEM values in Table~\ref{tab:cubic}.

\begin{table}
\caption{Cubic coefficients describing the normalized hadronic amplitude modulus.}
\label{tab:cubic}
\centering
\small
\begin{tabular}{lccc}
\hline\noalign{\smallskip}
Coefficient & Local$_{\rm ref}$ & NL$_{\rm exp}$ & TOTEM \\
\noalign{\smallskip}\hline\noalign{\smallskip}
$b_1$ (GeV$^{-2}$) & 10.68580 & 10.65824 & 10.64 \\
$b_2$ (GeV$^{-4}$) & $-3.48603$ & 4.81337 & 4.1 \\
$b_3$ (GeV$^{-6}$) & 28.04720 & 18.33725 & 10.3 \\
\noalign{\smallskip}\hline
\end{tabular}
\end{table}

The NL$_{\rm exp}$ configuration reproduces the linear coefficient $b_1$ and the positive quadratic curvature $b_2$ considerably better than the local reference configuration. The cubic coefficient $b_3$, however, still differs from the central TOTEM value. Thus, the agreement should be regarded as a consistency test of the parametrization rather than as a complete reproduction of the experimental fit.

\begin{figure}
\centering
\includegraphics[width=0.6\textwidth]{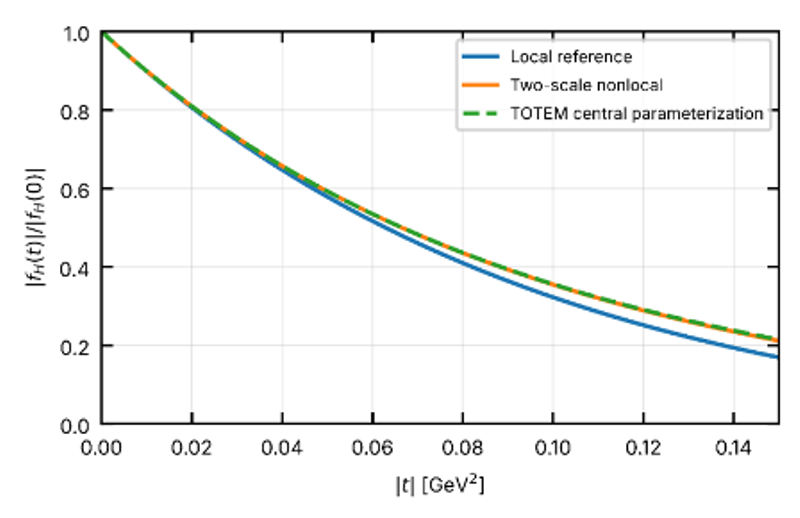}
\caption{Normalized modulus of the full hadronic amplitude, $|f_H(t)|/|f_H(0)|$, for the local reference and the experimentally constrained two-scale nonlocal configuration, compared with the central-value TOTEM forward-cone parameterization at $\sqrt s=13$~TeV.}
\label{fig:fig4}
\end{figure}

\begin{figure}
\centering
\includegraphics[width=0.6\textwidth]{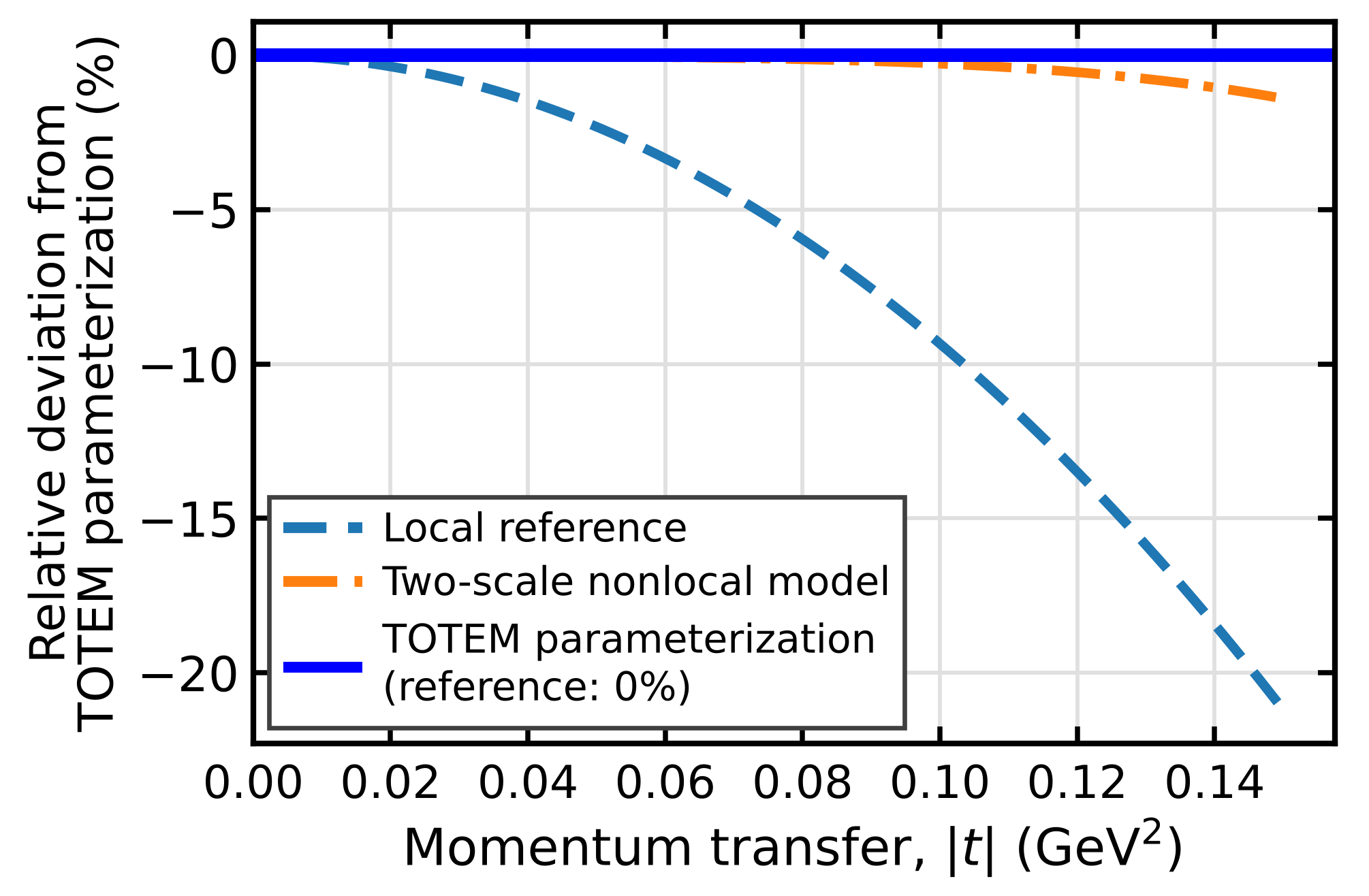}
\caption{Relative deviation of the normalized hadronic amplitude from the central-value TOTEM forward-cone parameterization at $\sqrt s=13$~TeV.}
\label{fig:fig5}
\end{figure}

The comparison is illustrated in Fig.~\ref{fig:fig4}, which shows the normalized amplitude moduli, and Fig.~\ref{fig:fig5}, which presents their relative deviations from the TOTEM parametrization. The RMS residuals obtained in the numerical fits are $2.79\cdot10^{-4}$ for Local$_{\rm ref}$ and $9.67\cdot10^{-5}$ for NL$_{\rm exp}$. These values refer to the present unweighted fitting procedure and should not be interpreted as experimental uncertainties. The comparison does not include the propagation of the TOTEM coefficient uncertainties, and the larger number of adjustable parameters in NL$_{\rm exp}$ should also be kept in mind.

We next use the full hadronic amplitudes of Local$_{\rm ref}$ and NL$_{\rm exp}$ in the KL expression for the Coulomb--nuclear interference cross section and perform conventional West--Yennie fits in the interval $10^{-3}\le|t|\le10^{-2}\GeV^2$. For the full phase prescription, the fitted values are $\rho_{\rm fit}=0.09975811$ for Local$_{\rm ref}$ and $\rho_{\rm fit}=0.09943466$ for NL$_{\rm exp}$. The corresponding overall CNI shifts are $\Delta\rho_{\rm CNI}=-2.4189\cdot10^{-4}$ and $-5.6534\cdot10^{-4}$, respectively. The additional nonlocal shift is therefore $\Delta\rho_{\rm NL,exp}=-3.2345\cdot10^{-4}$. With the simple phase, the corresponding additional shift is $\Delta\rho_{\rm NL,exp}=-3.5121\cdot10^{-4}$. These differences characterize the change between the two hadronic configurations and should be distinguished from the overall CNI extraction bias. The corresponding fit parameters for both prescriptions are listed in Table~\ref{tab:exp}.

\begin{table*}
\caption{KL-to-WY extraction results for the Local$_{\rm ref}$ and NL$_{\rm exp}$ configurations.}
\label{tab:exp}
\centering
\small
\resizebox{\linewidth}{!}{%
\begin{tabular}{lcccc}
\hline\noalign{\smallskip}
Parameter & Local$_{\rm ref}$, full phase & NL$_{\rm exp}$, full phase & Local$_{\rm ref}$, simple phase & NL$_{\rm exp}$, simple phase \\
\noalign{\smallskip}\hline\noalign{\smallskip}
$\sigma^{\rm fit}_{\rm tot}$ (mb) & 110.08087 & 110.05472 & 110.10352 & 110.07693 \\
$\rho_{\rm true}$ & 0.100000 & 0.100000 & 0.100000 & 0.100000 \\
$\rho^{\rm WY}_{\rm fit}$ & 0.09975811 & 0.09943466 & 0.09671313 & 0.09636192 \\
$B_{\rm fit}$ (GeV$^{-2}$) & 21.44184 & 21.20256 & 21.43496 & 21.19596 \\
$\Delta\rho_{\rm CNI}$ & $-2.4189\cdot10^{-4}$ & $-5.6534\cdot10^{-4}$ & $-3.28687\cdot10^{-3}$ & $-3.63808\cdot10^{-3}$ \\
$Q_{\min}$ & $4.8484\cdot10^{-10}$ & $1.1400\cdot10^{-9}$ & $5.525\cdot10^{-10}$ & $1.020\cdot10^{-9}$ \\
\noalign{\smallskip}\hline
\end{tabular}}
\end{table*}

As explained in Sect.~\ref{sec:fit}, $Q_{\min}$ is a measure of the agreement between two theoretical distributions within a selected interval. The two-scale configuration also produces a nonzero Born-level curvature, $\eta(1-\eta)(B_1-B_2)^2/4\approx16.14\GeV^{-4}$. This quantity characterizes the curvature generated by the two-scale structure at the Born level. Its presence, together with the differences between the Local$_{\rm ref}$ and NL$_{\rm exp}$ amplitude profiles, indicates that the transverse structure may affect the CNI extraction beyond the forward normalization and the leading slope.

Overall, a comparison within the NL$_{\rm exp}$ approach shows that a two-scale profile, constrained by experimental data, makes it possible to reproduce key features of the hadronic forward-scattering amplitude, while simultaneously leading to a configuration-dependent variation in the value of the parameter $\rho$, as determined via the standard WY procedure. The magnitude and sign of this additional shift depend on the hadronic parametrization, the phase prescription, and the fitted momentum-transfer interval. It should therefore not be interpreted as a universal correction to $\rho$.

\section{Discussion}
\label{sec:disc}

The transverse structure of the hadronic eikonal can influence the value of $\rho$ extracted from CNI even when the underlying forward observables are kept fixed. The relevant effect is not the mere appearance of a non-exponential amplitude, since eikonalization generates it already for a local single-scale profile; rather, the two-scale construction modifies the momentum-transfer dependence of the complete eikonalized amplitude relative to the local reference. The effective slope $B_{\rm eff}(t)$ is a useful diagnostic, but it characterizes only the modulus of the amplitude: the extracted $\rho$ also depends on the complex amplitude, the Coulomb contribution and the fitting prescription.

The KL-to-WY procedure separates the overall extraction bias from the additional change due to the transverse structure. For NL$_1$ and NL$_2$, the additional shifts obtained with the full WY phase are of order $10^{-5}$. The cutoff-stability tests described in Sect.~\ref{sec:fit} show changes in the fitted quantities of less than $10^{-6}$ when the upper limit of the KL integration is increased from 8 to $16\GeV^2$. However, the closure-test residual varies with the input slope $B$ at the level of $10^{-5}$ (Appendix~\ref{app:closure}). Therefore, the NL$_1$ and NL$_2$ shifts are comparable to the variation observed in the closure test and cannot be regarded as quantitatively established evidence for compensation of the negative extraction bias.

For the experimentally constrained NL$_{\rm exp}$ configuration, the additional shift relative to Local$_{\rm ref}$ is negative and exhibits a pronounced dependence on the upper limit of the fitting interval. Its magnitude increases from approximately $-3.23\cdot10^{-4}$ in the principal interval to $-1.57\cdot10^{-3}$ at $|t|_{\max}=0.02\GeV^2$ and $-8.36\cdot10^{-3}$ at $|t|_{\max}=0.05\GeV^2$. This pronounced interval dependence demonstrates that the value of $\rho$ extracted through a conventional single-exponential WY fit is sensitive not only to the forward hadronic amplitude but also to its non-exponential curvature over the fitted momentum-transfer range.

The results are conditional on the adopted KL-to-WY procedure and are not formalism-independent corrections: $\Delta\rho_{\rm NL}$ is a difference between fitted values of $\rho$, not between Coulomb phases. The functional~\eqref{eq:Q} defines a theory-to-theory comparison with a logarithmic, unweighted measure; a fit to measured differential cross sections would also require statistical weights, correlated uncertainties, normalization effects and a flexible parametrization of the hadronic amplitude. The model is neither a unique microscopic description of the proton nor a precision fit to data, and a more complete assessment requires comparison with measured cross sections and with alternative CNI formalisms.

\section{Conclusions}
\label{sec:concl}

We have investigated how the transverse structure of the hadronic interaction affects the extraction of $\rho$ from the Coulomb--nuclear interference region, using a minimal two-scale nonlocal eikonal compared with a local reference at fixed forward observables. Non-exponential behaviour is already generated by eikonalization in the local model; an additional transverse scale further modifies the momentum-transfer dependence of the complete amplitude and its effective slope.

Incorporating the complete amplitudes into the KL representation and fitting with the conventional WY parametrization allowed us to separate the overall extraction bias from the additional contribution due to the transverse structure. With the full WY phase, the additional contribution for NL$_1$ and NL$_2$ is of order $10^{-5}$ in the principal interval, which calls for caution, whereas a truncated phase without form-factor terms gives a spurious shift of about $3\cdot10^{-3}$. For the experimentally constrained NL$_{\rm exp}$ configuration the shift relative to Local$_{\rm ref}$ is negative, approximately $-3.23\cdot10^{-4}$ with the full phase, and depends strongly on the upper limit of the fitting interval, which shows that a single-exponential WY extraction is sensitive to the curvature of the amplitude.

Neither the magnitude nor, in general, the sign of the additional contribution is universal: it depends on the transverse parametrization, the phase prescription and the momentum-transfer interval. The results are a controlled phenomenological study of model-dependent sensitivity within the KL-to-WY framework, not a universal correction to the measured $\rho$. Comparisons with measured differential cross sections, including correlated uncertainties and normalization effects, and with alternative CNI formalisms are the natural next step.

\begin{acknowledgements}
The authors used the AI assistant Claude 3.7 Sonnet for language editing.
\end{acknowledgements}

\section*{Statements and Declarations}

\textbf{Competing interests.} The authors declare that they have no competing interests.

\textbf{Funding.} The authors declare that no funds, grants, or other support were received during the preparation of this manuscript.

\textbf{Data availability statement.} This manuscript has no associated experimental data. The numerical results are generated by the calculations described in the text. Data sharing is not applicable to this article as no datasets were generated or analysed during the current study.

\textbf{Code availability statement.} The numerical code used for the closure test and for the KL-to-WY calculations is available from the corresponding author upon reasonable request.

\textbf{Author contributions.} S.~Abdulvahabova proposed the research idea. All authors contributed to the derivations, analysis, and preparation of the manuscript.

\appendix
\section{Closure test of the KL-to-WY procedure}
\label{app:closure}
\renewcommand{\theequation}{A.\arabic{equation}}
\setcounter{equation}{0}

The purpose of this test is to separate the systematic uncertainty of the KL-to-WY comparison itself from the effect of the transverse hadronic structure studied in the main text.

\subsection{Set-up}
We replace the eikonalized hadronic amplitude by a purely exponential one,
\begin{equation}
f_H(s,t)/s=(\sigma_{\rm tot}/4\pi)(\rho_{\rm true}+i)\exp(Bt/2),
\end{equation}
with $\sigma_{\rm tot}=110$~mb, $\rho_{\rm true}=0.1$ and $B=20$, 23.78 and $26\GeV^{-2}$. For this amplitude the full West--Yennie phase of Eq.~\eqref{eq:phiWY} is the standard result of the eikonal analysis~\cite{Cahn}. The Coulomb--nuclear interference cross section is calculated from Eqs.~\eqref{eq:dsCN}--\eqref{eq:dsCN2} with the dipole form factor ($\Lambda^2=0.71\GeV^2$), and fitted with Eq.~\eqref{eq:dsWY} in the principal interval $10^{-3}\le|t|\le10^{-2}\GeV^2$, using the same functional $Q$~\eqref{eq:Q} and 25 points uniformly distributed in $\ln|t|$.

\subsection{Result}
The fitted values are given in Table~\ref{tab:A1}. With the full phase, $\rho_{\rm true}$ is recovered with a residual of about $-3.3\cdot10^{-4}$, which varies by about $10^{-5}$ across the three slopes. With the truncated phase the deviation is about $-3\cdot10^{-3}$, consistent with Table~\ref{tab:main}. All values in Table~\ref{tab:A1} were obtained using our numerical implementation of the KL-to-WY procedure.

\begin{table}
\caption{Closure test: KL calculation for an exact exponential amplitude ($\rho_{\rm true}=0.1$) fitted with the WY parametrization.}
\label{tab:A1}
\centering
\small
\begin{tabular}{ccccc}
\hline\noalign{\smallskip}
Input $B$ (GeV$^{-2}$) & $\rho_{\rm fit}$, simple phase & $\Delta\rho$, simple & $\rho_{\rm fit}$, full phase & $\Delta\rho$, full \\
\noalign{\smallskip}\hline\noalign{\smallskip}
20.00 & 0.096458 & $-3.54\cdot10^{-3}$ & 0.099680 & $-3.20\cdot10^{-4}$ \\
23.78 & 0.096883 & $-3.12\cdot10^{-3}$ & 0.099671 & $-3.29\cdot10^{-4}$ \\
26.00 & 0.097085 & $-2.91\cdot10^{-3}$ & 0.099669 & $-3.31\cdot10^{-4}$ \\
\noalign{\smallskip}\hline
\end{tabular}
\end{table}

\subsection{Interpretation}
The closure test indicates that, for the exponential hadronic amplitude considered here, the full-phase KL-to-WY procedure leaves a residual shift in the extracted value of $\rho$ of approximately $-3.3\cdot10^{-4}$. Its variation over the three tested slopes is of order $10^{-5}$. This residual characterizes the mismatch between the KL-generated cross section and the WY fitting parametrization for the present test conditions. It should therefore be taken into account when interpreting the absolute values of $\Delta\rho_{\rm CNI}$. The extent to which this residual cancels in differences between different hadronic configurations is not assumed a priori and should be assessed by comparing the corresponding results. In particular, the NL$_1$ and NL$_2$ shifts, which are also of order $10^{-5}$, must be interpreted with caution.


\end{document}